\documentclass[
reprint,
superscriptaddress,
showpacs,
preprintnumbers,
nofootinbib,
amsmath,
amssymb,
aps,
prd,
dvipsnames,
floatfix
]{revtex4-2}
\usepackage{amsmath}
\usepackage{amsfonts}
\usepackage{amssymb}
\usepackage{mathrsfs}
\usepackage{slashed}
\usepackage{graphicx}
\usepackage[dvipsnames]{xcolor}
\usepackage{array}[=2016-10-06]
\usepackage{multirow,makecell}
\usepackage{listings}
\usepackage{upgreek}
\usepackage{bm}
\usepackage[normalem]{ulem}
\usepackage{booktabs}
\usepackage{xspace}
\usepackage{physics}
\usepackage{adjustbox}
\usepackage{chemformula}
\usepackage[inline]{enumitem}
\usepackage{fontawesome5} %
\usepackage[colorlinks=true,linkcolor=purple,citecolor=purple,allcolors=purple]{hyperref}
\usepackage[capitalise]{cleveref}

\usepackage{xcolor}
\definecolor{gesfpurple}{rgb}{0.47,0.19,0.42}

\definecolor{gesflanse}{rgb}{0.00,0.50,0.50}

\definecolor{gesfblue}{rgb}{0.08,0.42,0.76}

\definecolor{gesfred}{rgb}{1,0,0}

\definecolor{gesfwhite}{rgb}{1,1,1}

\definecolor{gesfblack}{rgb}{0,0,0}

\newcommand{\geqn}[1]{Eq.\,\hypersetup{linkcolor=blue}(\ref{#1})\hypersetup{linkcolor=blue}}

\makeatletter
\let\originalappendix\appendix
\renewcommand{\appendix}{\def\cref@section@alias{appendix}\originalappendix}
\makeatother

\definecolor{orcidlogocol}{HTML}{A6CE39}
\usepackage{isotope}

\definecolor{brightpink}{rgb}{1.0, 0.0, 0.5}
\definecolor{emerald}{rgb}{0.31, 0.78, 0.47}
\definecolor{limegreen}{rgb}{0.2, 0.8, 0.2}
\definecolor{blue-violet}{rgb}{0.33, 0.17, 0.89}

\usepackage{makecell}
\usepackage{tabularx}
\newcolumntype{C}[1]{>{\centering\arraybackslash}m{#1}} %
\newcolumntype{P}[1]{>{\centering\arraybackslash}p{#1}} %
\newcolumntype{Y}[1]{>{\centering\arraybackslash\hsize=#1\hsize}X}

\definecolor{MH}{rgb}{0.0,0.6,0.9}

\DeclareTextCommand{\k}{OT1}[1]{{\fontencoding{T1}\selectfont\k{#1}}}

\begin{document}

\title{
TeV-Scale Right-Handed Neutrinos and Leptogenesis \\from Heavy Higgsino Dark Matter and High-Scale Inflaton
}

\author{Jie Sheng}
\email{jie.sheng@ipmu.jp}
\affiliation{Kavli IPMU (WPI), UTIAS, University of Tokyo, Kashiwa, 277-8583, Japan}

\author{Salvador Urrea}
\email{salvador.urrea@ijclab.in2p3.fr}
\affiliation{P\^ole Th\'eorie, Laboratoire de Physique des 2 Infinis Ir\`ene Joliot-Curie (UMR 9012), CNRS/IN2P3, 15 Rue Georges Clemenceau, 91400 Orsay, France}

\author{Tsutomu T. Yanagida}
\email{tsutomu.tyanagida@gmail.com}
\affiliation{Kavli IPMU (WPI), UTIAS, University of Tokyo, Kashiwa, 277-8583, Japan}

\begin{abstract}

Higgsinos with masses of order $100\,\mathrm{TeV}$ or above
are well motivated by recent direct detection data and can evade
solar capture constraints. Their thermal overproduction
motivates nonthermal production with low-temperature reheating.
We investigate a supersymmetric scenario in which a high-scale
inflaton decays predominantly into right-handed neutrinos (RHNs)
through a naturally feeble coupling. For prompt RHN decays,
reproducing the observed dark matter abundance requires
reheating temperatures too low for successful leptogenesis.
Relativistic time dilation can delay RHN decays, allowing
cosmological redshift to reduce their energies and thereby
suppress higgsino production during the thermalization cascade.
Remarkably, simultaneously explaining the observed dark matter
abundance and baryon asymmetry selects TeV-scale RHNs with
a relative mass splitting of $\Delta M/M_N\sim10^{-12}$--$10^{-8}$
to generate the required CP asymmetry. The small mass splitting is, however, shown to be
technically natural. Our work thus provides a novel scenario for low-scale heavy dark matter production and leptogenesis following high-scale inflation. 

\end{abstract}

\maketitle

\section{Introduction}

The existence of dark matter (DM) is established by astrophysical and cosmological observations, yet its particle nature remains unknown~\cite{Planck:2018vyg,Bertone:2004pz,Bertone:2016nfn,Bauer:2017qwy}. Supersymmetric weakly interacting massive particles~\cite{Martin:1997ns,Jungman:1995df,Kowalska:2018toh,Nagata:2014wma,Sheng:2026aro}, including higgsinos, winos, and binos, have long provided well-motivated DM candidates and targets for direct detection~\cite{Schumann:2019eaa,Billard:2021uyg}. Recently, the LUX-ZEPLIN (LZ) experiment reported a nuclear-recoil candidate with energy $E_R=248\pm23\,(\mathrm{stat})\pm23\,(\mathrm{sys})~\mathrm{keV}$ in a $2.84$ tonne-year exposure. Among the signal models tested, the largest local significance is $3.4\sigma$, corresponding to a global significance of $2.6\sigma$ after accounting for the look-elsewhere effect~\cite{LZ:2026axp}. While a high-energy recoil is difficult to accommodate with conventional elastic scattering, it can arise naturally from inelastic higgsino DM: the lighter neutral higgsino scatters into its heavier partner, with a mass splitting of a few hundred keV favoring energetic nuclear recoils~\cite{Fan:2026kxx,Freese:2026sga,Wu:2026nhi,Yin:2026jnn,DiMauro:2026ldr,Du:2026guj,Rodd:2026tyn,Bisal:2026khf,Cheung:2026byg,Khan:2026pgu,Freese:2026mfi,Wang:2026ssg,Li:2026bkk}.

The conventional thermal higgsino, with mass $m_\chi\simeq1.1~\mathrm{TeV}$, nevertheless faces substantial constraints. The same inelastic scattering can capture higgsinos in the Sun, where their subsequent annihilation into Standard Model (SM) particles produces high-energy neutrinos constrained by IceCube and Super-Kamiokande~\cite{Pospelov:2026ewn,Bose:2026ndd,Nguyen:2026lui,DiMauro:2026dqp}.\footnote{Solar capture and annihilation can constrain a broader class of inelastic and elastic DM interpretations of the LZ event~\cite{Bose:2026szs}. Depending on the model, the tension may be alleviated by modifying the high-velocity tail of the Galactic DM distribution, thereby allowing a larger splitting while retaining a terrestrial signal~\cite{Ghosh:2026txe,Luengas:2026tlf,Graham:2026huo,Wu:2026nhi,Freese:2026mfi,OHare:2026nqi,Das:2026jsq}, or by considering asymmetric DM with suppressed self-annihilation~\cite{Sheng:2026tqt,Nagata:2026pbj,Nagata:2026dvi,Chanda:2026wdl}.} Moreover, the thermal-higgsino interpretation can predict additional events in the empty high-energy sideband of the LZ search~\cite{Rodd:2026tyn,Langhoff:2026ujr,Freese:2026mfi}.

A viable alternative is a much heavier higgsino~\cite{Pallis:2026jdc,Hor:2026voa,Freese:2026mfi,Ibe:2026hyg,Langhoff:2026ujr,Li:2026bkk,Unwin:2026qep,Buttazzo:2026gxa}. An approximate likelihood analysis including the recoil candidate and the empty high-energy sideband finds a compatible heavy-higgsino region, $m_\chi\sim10^5$--$10^6~\mathrm{GeV}$~\cite{Langhoff:2026ujr}. For such heavier higgsinos, solar capture is suppressed by both the smaller incident number flux and the reduced efficiency of gravitational capture in individual scatterings. The heavy-higgsino region can therefore accommodate the LZ candidate while evading the solar-neutrino bounds, making it a compelling interpretation of the event.

The cosmology of such a heavy higgsino is nontrivial~\cite{Langhoff:2026ujr,Ibe:2026hyg,Pallis:2026jdc,Feldstein:2013uha,Unwin:2026qep,Hor:2026voa,Li:2026bkk,Bernal:2026clv,Bernal:2026vbg,Buttazzo:2026gxa}. Its electroweak interactions are fixed, and conventional thermal freeze-out leads to a severe overabundance; part of the mass range also approaches or exceeds the partial-wave unitarity bound for standard thermal relics~\cite{Griest:1989wd}.\footnote{This challenge extends beyond higgsinos. At fixed local mass density, the DM number density decreases as $1/m_\chi$, weakening direct-detection constraints at large masses. Heavy particles with sizable SM interactions may therefore evade direct searches while being overproduced through conventional thermal freeze-out.} Several cosmological histories have been proposed to obtain the observed abundance, including thermal production followed by entropy dilution~\cite{Bernal:2023ura,Langhoff:2026ujr,Ibe:2026hyg} and out-of-equilibrium production during low-temperature reheating~\cite{Pallis:2026jdc,Feldstein:2013uha}. This raises the question of how such a low reheating temperature can be reconciled with the generation of the baryon asymmetry~\cite{Dine:2003ax,Fukugita:1986hr} and with an inflationary model~\cite{Starobinsky:1980te,Guth:1980zm,Linde:1981mu,Albrecht:1982wi}. 

The compatibility of heavy electroweak-doublet DM with nonthermal leptogenesis has been studied~\cite{Ibe:2026hyg}, assuming a relatively low inflaton mass, which allows the observed DM abundance and baryon asymmetry to be simultaneously reproduced in the regime of prompt decay of right-handed neutrinos (RHNs). However, a complete high-scale inflationary framework that connects the reheating history, higgsino production, and baryogenesis is still missing and of particular interest, since a large inflaton mass requires less tuning of the inflationary potential~\cite{Ellis:2023wic,Martin:2013tda,Choudhury:2013jya,Lalak:2007rsa,Allahverdi:2006we,Antoniadis:2017gjr,Izawa:2014gda}.
In such a
framework, however, achieving a sufficiently low reheating temperature
can be challenging, as inflaton couplings to matter may induce decay
channels that reheat the Universe too efficiently~\cite{
Allahverdi:2006pfc,Endo:2006xg,Antoniadis:2026bys,Endo:2006qk}.

In this work, we show that heavy higgsino DM and successful nonthermal leptogenesis~\cite{Lazarides:1990huy,Asaka:1999yd,Asaka:1999jb,Endo:2006nj,Allahverdi:2002gz} can be accommodated within a high-scale inflationary scenario. We consider a supersymmetric framework in which a high-scale inflaton decays predominantly into RHNs. When the RHNs are much lighter than the inflaton, they are produced ultrarelativistically and their decays are delayed by time dilation, allowing their energies to decrease substantially through cosmological redshift~\cite{Senami:2008yw,Mambrini:2026tla}. These decays generate a lepton asymmetry and reheat the SM bath to a low temperature. Meanwhile, their energetic SM decay products interact with the bath and produce higgsino pairs through a thermal cascade. The baryon asymmetry and the higgsino abundance are thus linked by the same RHN-driven reheating history.
For an inflaton mass $m_\phi=10^{13}~\mathrm{GeV}$, requiring the LZ-fitted higgsino parameters and baryon asymmetry selects RHN masses in the TeV range, which is also of interest for collider searches for heavy neutral leptons~\cite{CMS:2024xdq}. The required CP asymmetry can be obtained from a nearly degenerate RHN pair with mass splitting $\Delta M/M_N\sim10^{-12}-10^{-8}$.

\section{Heavy Higgsino Calls for Low Reheating Temperature}
\label{sec:higgsino}

Higgsinos are the fermionic partners of the two Higgs doublets in supersymmetric theories~\cite{Martin:1997ns,Jungman:1995df,Kowalska:2018toh,Nagata:2014wma}. In the limit where the other superpartners are heavy, their interactions with the SM are predominantly electroweak gauge interactions,
\begin{equation}
\mathcal{L}_{\widetilde H}
=
i\widetilde H_u^\dagger\bar{\sigma}^{\mu}D_{\mu}\widetilde H_u
+i\widetilde H_d^\dagger\bar{\sigma}^{\mu}D_{\mu}\widetilde H_d
-\left(\mu\,\widetilde H_u \widetilde H_d
+\mathrm{h.c.}\right),
\end{equation}
where $\widetilde H_{u,d}$ carry hypercharges $\pm1/2$, respectively. The spectrum contains two neutral Majorana fermions, $\chi_1$ and $\chi_2$, and a charged Dirac fermion, with a common mass scale $m_\chi\simeq|\mu|$. Assuming conserved $R$ parity, we identify the lightest state $\chi_1$ as the stable DM particle.

After electroweak symmetry breaking, mixing with bino and wino states much heavier than the higgsino splits the neutral components by
\begin{equation}
\delta\equiv m_{\chi_2}-m_{\chi_1}
\simeq
m_Z^2\left|
\frac{s_W^2}{M_{\Tilde{B}}}+\frac{c_W^2}{M_{\Tilde{W}}}
\right|,
\label{eq:higgsino_splitting}
\end{equation}
where $M_{\Tilde{B},\Tilde{W}}$ are the bino and wino masses, and $s_W \equiv \sin\theta_W$, $c_W \equiv \cos\theta_W$ with Weinberg angle $\theta_W$. The leading neutral-current interaction is off-diagonal,
\begin{equation}
\mathcal{L}_{Z}
=
\frac{i g_2}{2c_W}
Z_\mu\overline{\chi_2}\gamma^\mu\chi_1,
\end{equation}
so that tree-level $Z$ exchange induces endothermic scattering,
$\chi_1 A\to\chi_2 A$. This interaction provides the inelastic scattering process relevant to the LZ event.

For $m_\chi\gg m_W$, the leading $s$-wave effective annihilation cross section, including coannihilations among the nearly degenerate states, is~\cite{Arkani-Hamed:2006wnf,Safdi:2022xkm}
\begin{equation}
\begin{split}
\langle\sigma_{\rm ann}v\rangle
&\simeq
\frac{21g_2^4+3g_2^2g_Y^2+11g_Y^4}
{512\pi m_\chi^2}
\\
&\simeq
3.0\times10^{-26}
\left(\frac{1~\mathrm{TeV}}{m_\chi}\right)^2
\mathrm{cm^3\,s^{-1}},
\end{split}
\label{eq:higgsino_annihilation}
\end{equation}
where $g_2$ and $g_Y$ denote the $SU(2)_L$ and $U(1)_Y$ gauge coupling constants, respectively.
Standard thermal freeze-out therefore reproduces the observed DM abundance for $m_\chi\simeq1.1~\mathrm{TeV}$.

For the small splittings relevant to inelastic direct detection, however, this thermal higgsino is strongly constrained by solar capture~\cite{Pospelov:2026ewn}. Gravitational acceleration raises the incoming DM speed to approximately $1400~\mathrm{km\,s^{-1}}$ in the solar core, allowing inelastic scattering on heavy elements even when terrestrial scattering is suppressed. Captured higgsinos subsequently annihilate into $W^+W^-$ and $ZZ$, producing high-energy neutrinos. Their non-observation by IceCube requires $\delta\gtrsim506~\mathrm{keV}$ from tree-level processes alone, strengthened to approximately $566~\mathrm{keV}$ when loop-induced elastic cooling is included.

A simple way to weaken solar capture is to increase the higgsino mass: both the incident number density and the efficiency of capture in individual collisions decrease. This possibility is particularly interesting in light of the $248~\mathrm{keV}$ nuclear recoil candidate reported by LZ. An approximate likelihood analysis of the candidate and the empty high-energy sideband, together with solar-capture constraints, identifies a heavy-higgsino region around~\cite{Langhoff:2026ujr}
\begin{equation}
m_\chi\sim10^5\text{--}10^6~\mathrm{GeV},
\qquad
\delta\sim330\text{--}480~\mathrm{keV}.
\label{eq:heavy_higgsino_region}
\end{equation}

Such heavy higgsinos would greatly overproduce DM through conventional thermal freeze-out, since their annihilation cross section decreases approximately as $m_\chi^{-2}$. Their masses also approach or exceed the partial-wave unitarity bound of order $100~\mathrm{TeV}$ for standard thermal relics~\cite{Griest:1989wd,Smirnov:2019ngs,Qiu:2023bbp}. One possible solution is to dilute an initially thermal abundance through entropy production after freeze-out, which requires non-standard cosmology~\cite{Feldstein:2013uha,Langhoff:2026ujr,Ibe:2026hyg}. Here we instead consider higgsinos produced out of equilibrium 
during reheating. Even with electroweak interactions, higgsinos 
can remain out of chemical equilibrium if the reheating 
temperature $T_R$ is sufficiently low compared to the DM mass 
$m_\chi$~\cite{Bernal:2026clv}. For instance, Ref.~\cite{Feldstein:2013uha} found 
that the observed relic abundance of a heavy electroweak 
fermion doublet can be reproduced for 
$30\lesssim m_\chi/T_R\lesssim10^{3.5}$, depending on the 
reheating history. For $m_\chi=100~\mathrm{TeV}$, this 
corresponds to reheating temperatures ranging from approximately 
$30~\mathrm{GeV}$ to $3~\mathrm{TeV}$. The heavy higgsino 
interpretation of the LZ event thus motivates a cosmological 
scenario with a low reheating temperature. More generally, direct detection experiments 
can provide insights into the reheating history of the 
Universe~\cite{Bertou:2026osq}. In the following 
sections, we investigate how such temperatures can be realized 
within a high-scale inflationary framework while simultaneously 
accounting for the observed baryon asymmetry.

\section{High-Scale Inflaton Coupling to Right-Handed Neutrinos}
\label{sec:inflaton_decay}

We now describe an inflationary origin of the low reheating
temperature required above. The supersymmetric framework underlying our Higgsino DM scenario also provides a natural setting for inflation. In this framework, the inflaton can couple feebly to right-handed neutrinos and decay into them. Their subsequent decays reheat the SM bath and can give rise to nonthermal leptogenesis.

Chaotic inflation is an attractive large-field scenario in which
inflation can begin over a broad range of initial conditions.
Its realization in supergravity is facilitated by a shift
symmetry, $\phi\to\phi+i\alpha$, with real $\alpha$.
Following Ref.~\cite{Nakayama:2013txa}, we consider the Kahler and super potentials as
\begin{equation}
K=\frac{1}{2}(\phi+\phi^\dagger)^2+|X|^2+\cdots,
\qquad
W=m_\phi X\phi,
\label{eq:inflation_KW}
\end{equation}
where $\phi$ and $X$ are chiral superfields and $m_\phi$ is the
inflaton mass near the potential minimum.
The omitted terms stabilize $X$ and $\operatorname{Re}\phi$
near the origin. The canonically normalized inflaton,
$\varphi=\sqrt{2}\operatorname{Im}\phi$, then has
$V(\varphi)\simeq m_\phi^2\varphi^2/2$.\footnote{
The supergravity $F$-term potential is
\[
V_F=e^{K/M_{\rm P}^2}
\left[
K^{I\bar J}D_IW D_{\bar J}\overline W
-\frac{3|W|^2}{M_{\rm P}^2}
\right],
\]
where $D_IW=\partial_IW+(\partial_IK)W/M_{\rm P}^2$,
$K^{I\bar J}$ is the inverse K\"ahler metric, and
$M_{\rm P}\simeq2.4\times10^{18}\,{\rm GeV}$ is the reduced
Planck mass. Supersymmetry-breaking effects are neglected
during inflation.}
The shift symmetry of the Kahler potential prevents the exponential steepening of the inflaton potential in supergravity, thereby preserving its flatness. This naturally allows for the realization of chaotic inflation at super-Planckian field values.

Purely quadratic inflation predicts
$r\simeq8/N_e$, where $N_e$ is the number of inflationary
$e$-folds before the end of inflation, and is excluded by
the bound $r<0.036$ at $95\%$ confidence
\cite{BICEP:2021xfz}.
Polynomial extensions, $W=Xf(\phi)$, can flatten the potential
through interference between different powers of $\phi$,
thereby modifying $(n_s,r)$ \cite{Nakayama:2013txa}.
For example, the odd polynomial
$f(\phi)=m_\phi\phi+\lambda\phi^3/M_{\rm P}$ preserves the discrete
symmetry introduced below and retains a quadratic minimum.
The observed amplitude of primordial scalar fluctuations sets the overall scale of the inflationary potential. In polynomial chaotic inflation, its normalization can be reproduced with an inflaton mass of order $10^{13}~\mathrm{GeV}$, with the precise value depending on the potential parameters~\cite{Nakayama:2013txa}. We adopt 
\begin{equation}
    m_\phi=10^{13}~\mathrm{GeV}
\end{equation}
as a benchmark and in our following numerical analysis~\footnote{This polynomial inflation model is known to be consistent with all cosmological observations~\cite{Nakayama:2013txa}.}.
The detailed inflationary dynamics is beyond our scope;
perturbative reheating depends primarily on the potential
near this minimum.

We adopt the $Z_4\times U(1)_R$ charge assignments in
Table~\ref{tab:inflaton_charges}.
Here $N_i$ are three right-handed neutrino superfields,
$\Pi$ is a gauge-singlet superfield responsible for their
Majorana masses, and $H_u$ and $H_d$ are the two MSSM Higgs
doublets. The MSSM matter fields are grouped as
$\mathbf{10}=(Q,\overline U,\overline E)$ and
$\overline{\mathbf{5}}=(\overline D,L)$ of $SU(5)$, without assuming
grand unification.

\begin{table}[t]
\centering
\caption{
$Z_4\times U(1)_R$ charges of all the related fields.
The additive $Z_4$ charges are defined modulo four
and are generation independent.
}
\label{tab:inflaton_charges}
\begin{adjustbox}{scale=1.08,max width=\columnwidth}
\begin{tabular}{c|cccccccc}
\hline\hline
 & $\phi$ & $X$ & $\Pi$ & $N_i$
 & $H_u$ & $H_d$ & $\mathbf{10}$ & $\overline{\mathbf{5}}$ \\
\hline
$Z_4$     & 2 & 2 & 2 & 1 & -2 & -2 & 1 & 1 \\
$U(1)_R$ & 0 & 2 & 0 & 1 & 0 & 0 & 1 & 1 \\
\hline\hline
\end{tabular}
\end{adjustbox}
\end{table}

The relevant superpotential near the potential minimum is
\begin{equation}
\begin{split}
W \supset{}&
m_\phi X\phi+\frac{m_\phi}{M_{\rm P}}Y_{ij}\phi N_iN_j
+\frac{1}{2}\kappa_i\Pi N_iN_i \\
&+h_{\alpha i}L_\alpha H_uN_i+W_0 ,
\end{split}
\label{eq:inflaton_RHN_W}
\end{equation}
with repeated flavor indices summed and $W_0$ denoting the constant term in the superpotential associated with supersymmetry breaking.
The vacuum expectation value
$\langle\Pi\rangle$ breaks $Z_4$ to its $Z_2$ subgroup
and generates $M_i=\kappa_i\langle\Pi\rangle$.
We assume that inflaton decay is dominated by the displayed
inflaton--neutrino coupling.
Like the $m_\phi X \phi$ term, the interaction $\phi N_iN_j$
explicitly breaks the shift symmetry.
We assume that both terms are controlled by the same
symmetry-breaking parameter $m_\phi$.
Since the inflaton--neutrino coupling is dimensionless,
we normalize this parameter by the reduced Planck mass $M_{\rm P}$.
The resulting suppression by $m_\phi/M_{\rm P}$ naturally
leads to a feeble inflaton coupling to right-handed neutrinos that is crucial for the viability
of our scenario.

For illustration, consider a dominant coupling
$Y\equiv Y_{11}$.
The component interaction relevant for inflaton decay is
\begin{equation}
\mathcal L_{\rm int}\supset
-\left(\frac{Ym_\phi}{M_{\rm P}}\phi N_1N_1+{\rm h.c.}\right),
\label{eq:inflaton_RHN_interactions}
\end{equation}
where $N_1$ denotes  the charge conjugate state of the RHN fermion.
Although the constant term $W_0$ induces mixing between $\phi$ and $X^\dagger$ after inflation, this mixing can be sufficiently suppressed by supersymmetry-breaking effects, as discussed below. We therefore identify the inflaton mass eigenstate $\Phi$ predominantly with the inflaton component of $\phi$.
Neglecting final-state masses, one obtains

\begin{equation}
\begin{aligned}
\Gamma(\Phi\to N_1N_1)
&\simeq \frac{|Y|^2}{8\pi}
\frac{m_\phi^3}{M_{\rm P}^2}\\
&\simeq 6.9\,\mathrm{GeV}
\left(\frac{|Y|}{1}\right)^2
\left(\frac{m_\phi}{10^{13}\,\mathrm{GeV}}\right)^3.
\end{aligned}
\end{equation}
Owing to the Planck-scale suppression, the inflaton
decay width is naturally of order a few GeV for an
order-unity coupling $Y$ and an inflaton mass of
$m_\phi\sim10^{13}\,\mathrm{GeV}$.

For a single dominant RHN channel, this gives the inflaton width to leading order. While the inflaton width controls the reheating temperature in the prompt-decay regime, the subsequent evolution and decay of the RHNs must also be accounted for in the delayed-decay regime. We calculate the reheating history in the next section.

The RHN Yukawa interaction also permits three-body inflaton decay through a virtual RHN, $\Phi\to N_iN_i^*\to N_i\widetilde H\widetilde L_\alpha$. To estimate this contribution, consider one component channel with the effective interactions
\begin{equation}
\mathcal L_{\rm int}\supset
-\frac{g_i}{2}\Phi\overline N_i N_i
-\left(h_{\alpha i}\widetilde L_\alpha^*\overline{\widetilde H}P_RN_i+{\rm h.c.}\right).
\label{eq:inflaton_three_body_interaction}
\end{equation}
Here $g_i\sim Y_{ii}m_\phi/M_{\rm P}$ is the effective inflaton--RHN coupling. For $M_i\ll m_\chi+m_{\widetilde L}$ the virtual RHN is off shell throughout the accessible phase space. In a simplified spectrum with degenerate, kinematically accessible slepton components, summing over lepton flavors, electroweak components, and charge-conjugate channels gives the estimate
\begin{equation}
\frac{\Gamma_{3,i}}{\Gamma(\Phi\to N_iN_i)}
\simeq\frac{(h^\dagger h)_{ii}}{8\pi^2}\,I,
\quad
I\sim\ln\!\frac{m_\phi^2}{(m_\chi+m_{\widetilde L})^2},
\label{eq:inflaton_three_body_ratio}
\end{equation}
up to threshold and endpoint corrections and model-dependent channel multiplicities. The suppression of the three-body width comes from the additional RHN Yukawa factor $(h^\dagger h)_{ii}$. 
The neutrino Yukawa couplings $h_{\alpha i}$ in the
superpotential are related to the effective SM Yukawa
couplings by $y^\nu_{\alpha i}=h_{\alpha i}\sin\beta$,
where $v_u\equiv\langle H_u^0\rangle=v\sin\beta$
and $v\simeq174\,\mathrm{GeV}$.
For our numerical estimates, we take $\sin\beta\simeq1$.
For example, with the benchmarks discussed later, $M_i\simeq7~\mathrm{TeV}$, $(m_1^{\rm eff},m_2^{\rm eff})=(8.6,50)~\mathrm{meV}$, and $v_u\simeq174~\mathrm{GeV}$, the relation $(h^\dagger h)_{ii}=M_im_i^{\rm eff}/v_u^2$ gives $(h^\dagger h)_{ii}\sim 10^{-12}$. Here we denote by $m_i^{\rm eff}$ the effective light-neutrino
mass parameter.

Let $B_3$ and $B_N$ be the total inflaton branching fractions into the three-body and RHN-pair channels, respectively. The contribution of this decay to the final abundance can be written as
\begin{equation}
Y_\chi^{(3)}\sim \frac{B_3}{B_N}Y_N^{\rm dec},
\label{eq:inflaton_three_body_yield}
\end{equation}
where $Y_N^{\rm dec}$ denotes the total number of RHN decays per final entropy, including the dilution from the subsequent reheating history. For the Yukawa couplings above, Eq.~\eqref{eq:inflaton_three_body_ratio} gives $B_3/B_N$ of order $10^{-12}$ in the simplified spectrum. The delayed histories discussed below give an RHN decay yield of order $10^{-7}$, so $Y_\chi^{(3)}\sim10^{-19}$ is well below the observed higgsino yield. The benchmark parameters and reheating histories underlying this estimate will be discussed in detail in Secs.~\ref{sec:rhn_reheating} and~\ref{sec:leptongenesis}; we therefore neglect the direct three-body contribution in the following analysis.

In the supersymmetric framework considered here, inflaton 
decays into pairs of right-handed sneutrinos $\widetilde N_i$, 
the scalar superpartners of the RHNs $N_i$, may also occur. 
To justify the dominance of the RHN decay channels, we now 
examine under which conditions the sneutrino channels can 
be safely neglected. 

The quartic interaction $|\phi|^2|\widetilde N_i|^2$ does not induce single-inflaton decay around the potential minimum, where $\langle\phi\rangle\simeq 0$~\footnote{The $F$-term potential of the RHN superfields,
$|\partial W/\partial N|^2$,
also contains several cross terms that induce inflaton
decays into sneutrinos. However, for sufficiently large
$m_\Pi$ and $\langle\Pi\rangle$, the small couplings
$\kappa_i$ and $h_{\alpha i}$ suppress the branching
fractions of these channels to $B \lesssim 10^{-12}$.
Such decays do not lead to higgsino overproduction,
as can be seen, for instance, from the prompt-decay
estimate $m_\chi Y_\chi \sim (T_R/m_\phi)\,B\,m_\chi
\ll 10^{-10}\,\mathrm{GeV}$.}. 
A potentially more important contribution arises from the mixing between $\phi$ and $X^\dagger$. Indeed, the inflaton $F$-term gives rise to the scalar interaction
$Y_{ii}m_\phi^2 X^\dagger\widetilde N_i\widetilde N_i/M_{\rm P}+{\rm h.c.}$,
allowing $X$ to decay efficiently into sneutrino pairs. Since $\phi$ and $X$ are degenerate in mass in the supersymmetric limit, even a small off-diagonal mass-squared term of order $m_\phi m_{3/2}$ induced by the constant term $W_0$ in the superpotential can lead to nearly maximal mixing~\cite{Nakayama:2013txa}.

This mass degeneracy can, however, be lifted if $X$ couples directly to the supersymmetry-breaking sector. Let $Z$ be a supersymmetry-breaking field with $|F_Z|=\Lambda^2$, where $\Lambda$ denotes the supersymmetry-breaking scale, related to the gravitino mass by $m_{3/2}\sim\Lambda^2/M_{\rm P}$. In conventional gravity mediation, a generic matter field $Q$ acquires a soft mass through a Planck-suppressed Kahler interaction,
$K\supset -k|Z|^2|Q|^2/M_{\rm P}^2$,
yielding $m_{Q,\rm soft}^2\sim k m_{3/2}^2$. Here we assume that $X$ additionally couples to $Z$ through the exchange of heavy particles with masses of order $\Lambda$. Such an interaction can generate an effective Kahler term,
$K\supset -k'|Z|^2|X|^2/\Lambda^2$,
where $k$ and $k'$ are positive dimensionless coefficients of order unity. Consequently, $X$ acquires a much larger soft mass, $m_{X,\rm soft}^2\sim k'\Lambda^2\gg m_{3/2}^2$.
For $m_{3/2}\sim10^5$--$10^6\,\mathrm{GeV}$, the corresponding supersymmetry-breaking scale is $\Lambda\sim10^{12}\,\mathrm{GeV}$. The resulting mass-squared splitting between $\phi$ and $X$ is much larger than the off diagonal term, leading to a small mixing angle,
\begin{equation}
    \theta\sim\frac{m_\phi m_{3/2}}{k'\Lambda^2}
    \sim\frac{m_\phi}{k'M_{\rm P}}
    \sim\mathcal{O}(10^{-6}).
\end{equation}
The mixing induced decay rate into sneutrino pairs is therefore suppressed by a factor of $\theta^2$ relative to the RHN channel. We thus neglect inflaton decays into sneutrinos in the following analysis.

\section{Reheating through delayed RHN decays}
\label{sec:rhn_reheating}

We now follow the cosmological evolution from the onset of inflaton decay. Because the inflaton is much heavier than the RHNs, the latter can be produced with large Lorentz factors, and the resulting time dilation can substantially delay the transfer of energy to the SM bath. Their decays also generate the lepton asymmetry. In addition, the energetic SM decay products can produce higgsino pairs as they thermalize, even when the bath is much colder than the higgsino mass. In this section we first determine the energy transfer from RHNs to radiation and the resulting thermal history. The higgsino abundance and leptogenesis are discussed in the following sections.

The inflaton energy is transferred to the SM through
\begin{equation}
 \phi\to N_iN_i,
 \qquad
 N_i\to LH,\;\overline LH^\dagger .
\end{equation}
We take $m_\phi=10^{13}\,\mathrm{GeV}$ and assume that inflaton decays are dominated by two nearly degenerate RHNs, $M_1\simeq M_2\equiv M_N$, with branching fractions $B_i^\phi\equiv\mathrm{Br}(\phi\to N_iN_i)$ and $B_1^\phi=B_2^\phi=1/2$. The total decay width of $N_i$ in its rest frame is
\begin{equation}
 \Gamma_i=\frac{M_N^2m_i^{\rm eff\!}}{8\pi v^2}
 \simeq5.5\times10^{-10}\,\mathrm{GeV}
 \left(\frac{M_N}{7\,\mathrm{TeV}}\right)^2
 \left(\frac{m_i^{\rm eff}}{8.6\,\mathrm{meV}}\right),
 \label{eq:widths}
\end{equation}
where $m_i^{\rm eff}=v^2(y^{\nu\dagger}y^\nu)_{ii}/M_N$, $v\simeq174\,\mathrm{GeV}$, and we use $(m_1^{\rm eff},m_2^{\rm eff})=(8.6,50)\,\mathrm{meV}$. These values are consistent with the neutrino mass differences for normal ordering. For an inflaton at rest, the RHNs are injected with
\begin{equation}
 E_*=\frac{m_\phi}{2},
 \qquad
 p_*=\sqrt{\frac{m_\phi^2}{4}-M_N^2}.
 \label{eq:injection}
\end{equation}
If $M_N\ll m_\phi$, the RHNs are produced ultrarelativistically. In the cosmological frame, an RHN of energy $E=\sqrt{p^2+M_N^2}$ has the time-dilated decay rate
\begin{equation}
 \Gamma_i^{\rm lab}(p)=\Gamma_i\frac{M_N}{E}.
 \label{eq:rhn_lab_decay_rate}
\end{equation}

The RHN momentum redshifts during expansion, so both its energy and its decay rate evolve. To follow this evolution without assuming that the RHNs are either relativistic or nonrelativistic throughout, we solve the momentum-dependent Boltzmann equations for their phase-space distributions $f_i(p,t)$, keeping track of the time at which each RHN is produced~\cite{Bernal:2026lpr,Cosme:2026yxu,Bernal:2026ljj}. Their number density, energy density, and pressure are
\begin{equation}
 (n_i,\rho_i,P_i)=\frac{g_N}{2\pi^2}
 \int_0^\infty\!{\rm d}p\,p^2
 \left(1,E,\frac{p^2}{3E}\right)f_i,
 \label{eq:moments}
\end{equation}
where $g_N=2$ counts the spin degrees of freedom of each Majorana RHN. Neglecting RHN scatterings and inverse decays in the background evolution, the distributions obey
\begin{equation}
 (\partial_t-Hp\,\partial_p)f_i
 =
 \frac{4\pi^2B_i^\phi\Gamma_\phi\rho_\phi}
 {g_Nm_\phi p_*^2}\,\delta(p-p_*)
 -\Gamma_i\frac{M_N}{E}f_i .
 \label{eq:kinetic}
\end{equation}
The source describes continuous injection from inflaton decays, while the second term describes RHN decay with the time-dilation factor in Eq.~\eqref{eq:rhn_lab_decay_rate}.

The RHN distributions are evolved together with the inflaton and radiation energy densities:
\begin{align}
 \dot\rho_\phi+3H\rho_\phi
 &=-\Gamma_\phi\rho_\phi,
 \label{eq:phi}\\
 \dot\rho_R+4H\rho_R
 &=\sum_i\Gamma_iM_Nn_i,
 \label{eq:radiation}\\
 3 M_{\rm P}^2H^2
 &=\rho_\phi+\rho_R+\sum_i\rho_i .
 \label{eq:friedmann}
\end{align}
In the radiation source, the time-dilation factor $M_N/E$ cancels the energy $E$ released per decay. We assume that the SM decay products thermalize efficiently and define the bath temperature by $\rho_R=\pi^2g_*T^4/30$, with $g_*=106.75$. We define $T_R$ as the bath temperature at radiation equality, $\rho_R=\rho_{\rm tot}/2$.

Throughout this work, $T_{\max}$ denotes the highest temperature
of the SM bath sourced by RHN decays in this evolution.
The temperature can be much higher for a short time just after
inflation. In particular, gravitational scattering of the inflaton
condensate produces radiation even for very small inflaton decay
widths~\cite{Clery:2021bwz,Gross:2026bhe,Henrich:2024rux,Bernal:2021kaj,Barman:2022qgt}.
For quadratic inflaton oscillations and minimal gravitational couplings,
the corresponding radiation density peaks at
$a_{\max}^{\rm grav}/a_{\rm end}=(9/8)^2$, shortly after the
end of inflation with scale factor $a_{\rm end}$.
The temperature of this early bath can reach
$T_{\max}^{\rm grav}\sim10^{12}\,\mathrm{GeV}$
~\cite{Clery:2021bwz}.
To estimate the higgsino abundance originating from this early
bath, we conservatively assume that higgsinos reach thermal
equilibrium while still relativistic, yielding an initial
abundance of $Y_\chi^{\rm grav}\sim10^{-2}$, and neglect
subsequent annihilations. The entropy released by RHN decays dilutes this
abundance to
\begin{equation}
\begin{split}
  Y_\chi(a_R)
  &\sim Y_\chi^{\rm grav}
  \frac{s(a_{\max}^{\rm grav})}{s(a_R)}
  \left(\frac{a_{\max}^{\rm grav}}{a_R}\right)^3\\
  &\sim Y_\chi^{\rm grav}
  \left(
    \frac{a_{\max}^{\rm grav}}{a_R}
    \frac{T_{\max}^{\rm grav}}{T_R}
  \right)^3,
\end{split}
\end{equation}
For the delayed-decay benchmark considered below,
$T_R (a_R)\sim10^2\,\mathrm{GeV}$ and
$a_{\max}^{\rm grav}/a_R\simeq a_{\rm end}/a_R\sim10^{-16}$.
Taking $T_{\max}^{\rm grav}\sim10^{12}\,\mathrm{GeV}$, we obtain
$Y_\chi(a_R)\sim10^{-20}$, several orders of magnitude below
the observed DM yield, even for our conservative estimate. We therefore neglect the contribution
from this early thermal bath in the following.

\begin{figure*}[t]
\centering
\includegraphics[width=0.95\textwidth]{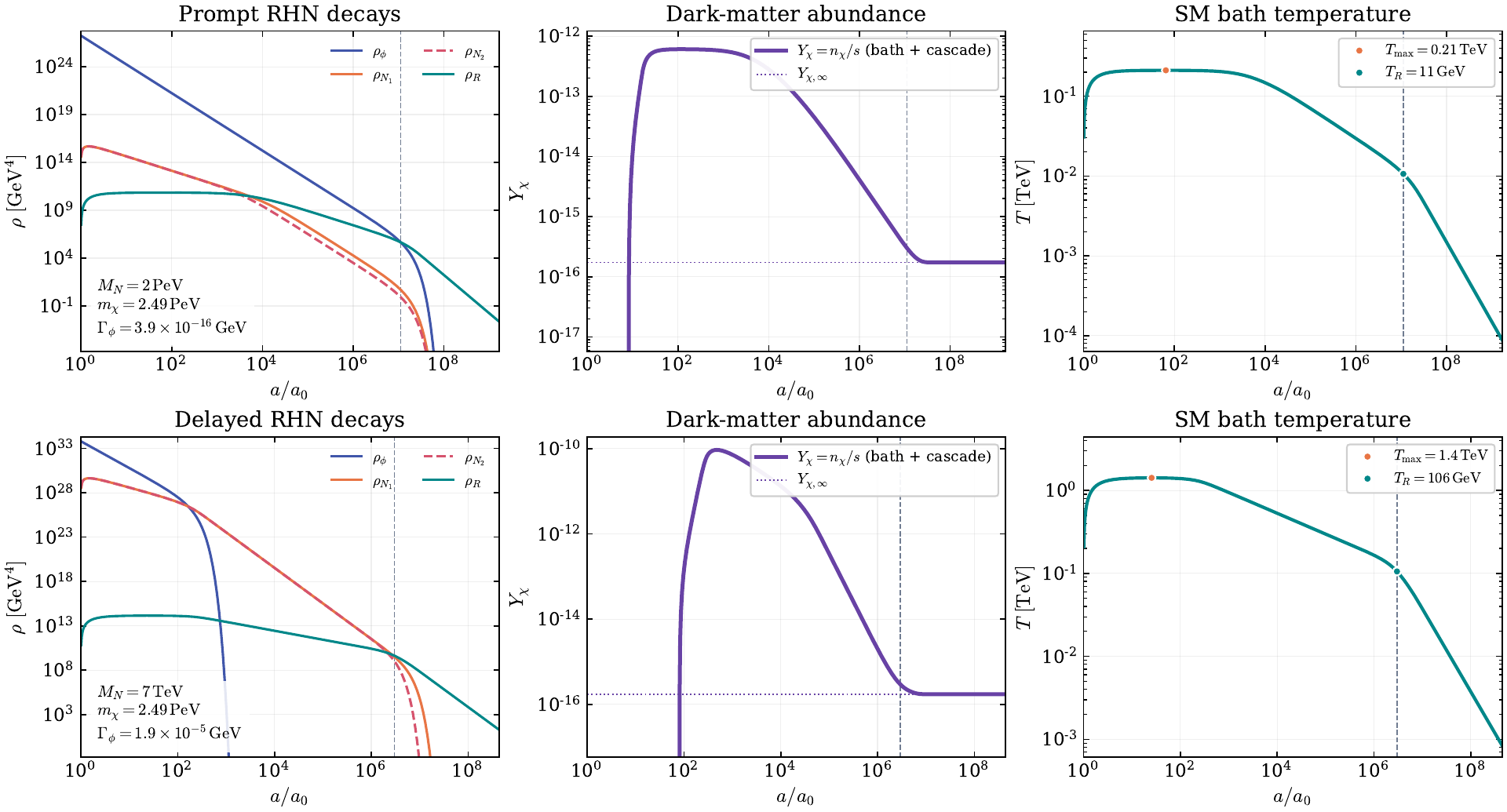}
\caption{Thermal histories for $m_\phi=10^{13}\,\mathrm{GeV}$ and $m_\chi=2.49\,\mathrm{PeV}$. The upper row shows a prompt-decay
benchmark with $M_N=2\,\mathrm{PeV}$ and
$\Gamma_\phi=3.9\times10^{-16}\,\mathrm{GeV}$; the lower row shows
a delayed-decay benchmark with $M_N=7\,\mathrm{TeV}$ and
$\Gamma_\phi=1.9\times10^{-5}\,\mathrm{GeV}$.
From left to right, the panels show the energy densities, the higgsino
yield $Y_\chi=n_\chi/s$ (including production from both the thermal bath and the thermalization cascade), and the bath temperature as functions of
$a/a_0$. Here $a_0$ is the scale factor at the start of the
numerical evolution, normalized to unity. The vertical dashed lines mark radiation equality, the
horizontal dotted lines show the final higgsino yield, and the dots
in the temperature panels mark $T_{\max}$ and $T_R$ for the bath produced by RHN decays. }
\label{fig:thermal_histories}
\end{figure*}

Figure~\ref{fig:thermal_histories} illustrates two representative RHN reheating histories that reproduce the observed higgsino relic abundance for fixed $m_\phi=10^{13}\,\mathrm{GeV}$ and the RHN couplings specified above. The upper row shows prompt decays for $(M_N,\Gamma_\phi)=(2\,\mathrm{PeV},3.9\times10^{-16}\,\mathrm{GeV})$, while the lower row shows delayed decays for $(M_N,\Gamma_\phi)=(7\,\mathrm{TeV},1.9\times10^{-5}\,\mathrm{GeV})$.

\paragraph*{I. Prompt RHN decays.}
If the time-dilated decay rate at injection satisfies $2\Gamma_iM_N/m_\phi\gtrsim\Gamma_\phi$, the RHNs decay rapidly near the epoch when most inflatons decay. Energy is then transferred to radiation on approximately the inflaton-decay timescale. Estimating the reheating temperature by assuming radiation equality at $H\sim\Gamma_\phi$ gives
\begin{equation}
 \begin{split}
 T_R&\sim
 \left(\frac{45}{\pi^2g_*}\right)^{1/4}
 \sqrt{\Gamma_\phi M_{\rm P}}\\
 &\simeq 14\,\mathrm{GeV}
 \left(\frac{g_*}{106.75}\right)^{-1/4}
 \left(\frac{\Gamma_\phi}{3.9\times10^{-16}\,\mathrm{GeV}}\right)^{1/2}.
 \end{split}
 \label{eq:TR_prompt_rhn}
\end{equation}
The upper panels illustrate this regime: the numerical solution gives $T_{\max}\simeq0.21\,\mathrm{TeV}$ and $T_R\simeq11\,\mathrm{GeV}$. The remaining difference from the analytical estimate reflects the continuous energy transfer, with radiation equality not occurring exactly at $H=\Gamma_\phi$. As discussed in Sec.~\ref{sec:leptongenesis}, the low reheating temperatures required to reproduce the higgsino relic abundance in the prompt-decay regime lead to insufficient baryon asymmetry in the setup considered here. We therefore focus on the delayed regime as follows.
\paragraph*{II. Delayed RHN decays.}
If $2\Gamma_iM_N/m_\phi\ll\Gamma_\phi$, the RHNs produced around $H\sim\Gamma_\phi$ survive the inflaton-decay epoch. In the lower panels of Fig.~\ref{fig:thermal_histories}, their relativistic population comes to dominate the energy density before decaying. To estimate the characteristic RHN decay time, we approximate RHN production as instantaneous at $H_*\sim\Gamma_\phi$, with $E_*=m_\phi/2$, and assume subsequent relativistic RHN domination. Then $E_N/E_*\simeq a_*/a$ and $H\simeq\Gamma_\phi(a_*/a)^2$. For the numerical estimates below, we fix $m_1^{\rm eff}=8.6\,\mathrm{meV}$ and $m_\phi=10^{13}\,\mathrm{GeV}$. Equating $H$ to the time-dilated decay rate of the more slowly decaying species gives
\begin{equation}
 \begin{split}
 H_{\rm dec}&\sim\Gamma_\phi^{1/3}
 \left(\frac{2\Gamma_1M_N}{m_\phi}\right)^{2/3}\\
 &\hspace{-1em}\simeq2.3\times10^{-14}\,\mathrm{GeV}\!
 \left(\frac{\Gamma_\phi}{1.9\times10^{-5}\,\mathrm{GeV}}\right)^{1/3}
 \left(\frac{M_N}{7\,\mathrm{TeV}}\right)^2.
 \end{split}
 \label{eq:Hdec}
\end{equation}
The corresponding characteristic energy is
\begin{equation}
 \begin{split}
 E_N^{\rm dec}
 &\sim\left(\frac{\Gamma_1M_NE_*^2}{\Gamma_\phi}\right)^{1/3}\\
 &\hspace{-1em}\simeq1.7\times10^8\,\mathrm{GeV}
 \left(\frac{\Gamma_\phi}{1.9\times10^{-5}\,\mathrm{GeV}}\right)^{-1/3}
 \left(\frac{M_N}{7\,\mathrm{TeV}}\right).
 \end{split}
 \label{eq:rhn_decay_energy}
\end{equation}
For the $M_N=7\,\mathrm{TeV}$ benchmark in the figure, this estimate gives $E_N^{\rm dec}\sim1.7\times10^8\,\mathrm{GeV}\gg M_N$, consistent with the relativistic approximation.
While the inflaton is still decaying, the temperature in the lower
right panel is nearly constant. Once RHN production ceases,
$n_i\propto a^{-3}$ and $H\propto a^{-2}$ as long as most RHNs
are still relativistic and have yet to decay. Equation~\eqref{eq:radiation}
then gives $\rho_R\propto a^{-1}$ and hence $T\propto a^{-1/4}$,
as in Ref.~\cite{Bernal:2026lpr}.

Estimating the reheating temperature by assuming radiation equality at $H\sim H_{\rm dec}$ yields
\begin{equation}
 \begin{split}
 T_R&\sim\left(\frac{45}{\pi^2g_*}\right)^{1/4}
 \sqrt{H_{\rm dec} M_{\rm P}}\\
 &\hspace{-1em}\simeq 106\,\mathrm{GeV}
 \left(\frac{\Gamma_\phi}{1.9\times10^{-5}\,\mathrm{GeV}}\right)^{1/6}
 \left(\frac{M_N}{7\,\mathrm{TeV}}\right).
 \end{split}
 \label{eq:TR_delayed}
\end{equation}
The delayed reheating temperature is therefore controlled primarily by the RHN mass and depends only weakly on the inflaton width. For the $7\,\mathrm{TeV}$ benchmark in Fig.~\ref{fig:thermal_histories}, the analytical estimate is in excellent agreement with the numerical result, $T_R\simeq106\,\mathrm{GeV}$, for which we also find $T_{\max}\simeq1.4\,\mathrm{TeV}$. The analytic expressions above are order-of-magnitude estimates: continuous RHN injection and decay, the two different RHN widths, and the definition of radiation equality are accounted for in the numerical evolution.

\section{Higgsino Production during Reheating}
\label{sec:higgsino_production}

Given the reheating histories obtained in the previous 
section, we now compute the higgsino relic abundance. 
In the scenario considered here, higgsinos are produced 
through two main mechanisms: scatterings among particles 
in the thermalized SM bath and scatterings between the 
energetic particles injected by RHN decays and particles 
in the thermal bath. The latter contribution arises during 
the thermalization of the RHN decay products and can be 
significant even when the bath temperature is well below 
the higgsino mass. We discuss both production mechanisms 
in turn.

\subsection{Production from the Thermal Bath}

We first consider higgsino production through scatterings 
of particles in the thermal SM bath. As discussed in 
Sec.~\ref{sec:higgsino}, for sufficiently low reheating 
temperatures, higgsinos can remain out of chemical 
equilibrium despite their electroweak interactions. 
The total higgsino number density $n_\chi$ obeys
\begin{equation}
\dot n_\chi+3Hn_\chi
=
-\langle\sigma_{\rm ann}v\rangle
\left(n_\chi^2-n_{\chi,\mathrm{eq}}^2\right)
\simeq
\langle\sigma_{\rm ann}v\rangle n_{\chi,\mathrm{eq}}^2,
\label{eq:higgsino_boltzmann}
\end{equation}
where $H$ is the Hubble expansion rate and
\begin{equation}
n_{\chi,\mathrm{eq}}\simeq
8\left(\frac{m_\chi T}{2\pi}\right)^{3/2}e^{-m_\chi/T}
\label{eq:higgsino_equilibrium_density}
\end{equation}
is the Maxwell--Boltzmann equilibrium density for $T\ll m_\chi$, including all eight approximately degenerate higgsino degrees of freedom. The approximate equality in Eq.~\eqref{eq:higgsino_boltzmann} applies when $n_\chi\ll n_{\chi,\mathrm{eq}}$. A sufficient condition for higgsinos to remain out of chemical equilibrium throughout the relevant production epoch is $n_{\chi,\mathrm{eq}}\langle\sigma_{\rm ann}v\rangle/H\ll1$.

The final abundance follows by integrating the source over the reheating history. For negligible initial abundance and subsequent annihilation,
\begin{equation}
Y_\chi^{\rm bath}\simeq\frac{1}{S_f}
\int dt\,a^3(t)\langle\sigma_{\rm ann}v\rangle
n_{\chi,\mathrm{eq}}^2(T),
\label{eq:higgsino_bath_yield}
\end{equation}
where $a$ is the scale factor and $S_f$ is the final comoving entropy. 

\subsection{Production from the Thermalization Cascade}
\label{sec:rhn_thermalization_cascade}

In addition to the contribution from the thermal bath, 
higgsinos can be produced during the thermalization of 
the RHN decay products. This contribution was studied 
in Ref.~\cite{Ibe:2026hyg} assuming that the RHNs produced 
in inflaton decays subsequently decay promptly. In such a scenario, reconciling the observed DM abundance 
with successful leptogenesis favors relatively low inflaton 
masses, which suppress higgsino production through the 
thermalization cascade without requiring excessively low 
reheating temperatures. However, in the 
delayed-decay regime, the RHN energies decrease through 
cosmological redshift before their decay, which can 
substantially suppress this contribution.

The energetic leptons and Higgs bosons produced in RHN decays
undergo successive gauge-induced splittings as they thermalize.
Examples include the nearly collinear emission of electroweak
gauge bosons, schematically represented by $L\to L+W^a$
and $H\to H+W^a$.
Both the RHN decay products and 
their splitting daughters can scatter with particles 
in the thermal bath and produce higgsino pairs even 
for $T\ll m_\chi$. For a hard particle of energy $E_d\gg T$, the splitting rate, including
the Landau--Pomeranchuk--Migdal suppression, is~\cite{Harigaya:2014waa,Mukaida:2022bbo}
\begin{equation}
\Gamma_{\rm split}(E_d)\sim
\alpha_2^2 T\sqrt{\frac{T}{E_d}}
\label{eq:rhn_cascade_split}
\end{equation}
with $\alpha_2 \equiv g_2^2/4\pi$.
For example, at $T\sim100\,\mathrm{GeV}$ and
$E_d\sim10^8\,\mathrm{GeV}$, this gives
$\Gamma_{\rm split}\sim10^{-4}\,\mathrm{GeV}$, much larger than
$H\sim10^{-14}\,\mathrm{GeV}$ and delayed decay of RHNs. Soft particles interact even faster,
with a parametric rate $\Gamma_{\rm soft}\sim\alpha_2^2T
\sim0.1\,\mathrm{GeV}$. Thus, once a soft bath is populated, it can
thermalize rapidly and subsequently injected particles can develop
cascades within a Hubble time~\cite{Harigaya:2013vwa}. These estimates assume an existing soft
population and do not establish how the initial bath forms. They also
neglect electroweak symmetry-breaking corrections near this
temperature and do not by themselves guarantee that higgsino pair
production is kinematically open.

Following Refs.~\cite{Harigaya:2014waa,Ibe:2026hyg}, we estimate the cascade contribution
as follows. A collision between a hard particle and a thermal particle
has center-of-mass energy squared $\sim E_dT$. Higgsino pair production
therefore requires the hard particle energy to be larger than a threshold energy $E_c$ as
\begin{equation}
E_d\gtrsim E_c\equiv\frac{m_\chi^2}{T},
\label{eq:rhn_cascade_threshold}
\end{equation}
up to factors of order unity. Near threshold, the cross section is
$\sigma_{\chi\chi}\sim\alpha_2^2/m_\chi^2$, and the density of thermal
particles is $n_{\rm SM}\sim T^3$. The production rate per hard
particle is then
\begin{equation}
\Gamma_{\chi\chi}(E_c)\sim
n_{\rm SM}\sigma_{\chi\chi}
\sim\frac{\alpha_2^2T^3}{m_\chi^2}.
\label{eq:rhn_cascade_pair_rate}
\end{equation}

Let $Q_{\rm hard}$ be the energy injected per unit volume and time into
particles capable of reaching the higgsino production threshold. During
a short interval $\Delta t$, energy conservation gives a cumulative
number density of order $Q_{\rm hard}\Delta t/E_d$ passing through
the energy scale $E_d$. The probability of producing a higgsino pair
before the next splitting is of order
$\Gamma_{\chi\chi}/\Gamma_{\rm split}$. Hence
\begin{equation}
n_\chi^{\rm cas}(E_d)\sim
\frac{\Gamma_{\chi\chi}(E_d)}{\Gamma_{\rm split}(E_d)}
\frac{Q_{\rm hard}\Delta t}{E_d}
\sim\frac{T^{3/2}Q_{\rm hard}\Delta t}
{m_\chi^2\sqrt{E_d}}.
\end{equation}
The contribution is dominated by energies near $E_c$. Evaluating the
estimate at threshold, we obtain the higgsino source term
\begin{equation}
S_{\rm cas}\equiv\frac{n_\chi^{\rm cas}}{\Delta t}
\sim Q_{\rm hard}\frac{T^2}{m_\chi^3}.
\label{eq:rhn_cascade_scaling}
\end{equation}

For prompt RHN decays, $Q_{\rm hard}\simeq\Gamma_\phi\rho_\phi$,
as in Ref.~\cite{Ibe:2026hyg}, provided the injected particles are
above threshold. In the delayed case, the RHN momenta redshift before
decay, and $Q_{\rm hard}$ must be determined from the RHN distribution
and the energies of its decay products.

Consider an RHN with energy $E=\sqrt{p^2+M_N^2}$ and momentum $p$ in
 the plasma frame. Neglecting the masses of the SM decay products, each
daughter in $N_i\to LH$ has energy $M_N/2$ in the RHN rest frame. A
Lorentz boost gives
\begin{equation}
E_{d,1}=\frac{E+p\cos\theta^*}{2},\qquad
E_{d,2}=\frac{E-p\cos\theta^*}{2},
\end{equation}
where $\theta^*$ is the angle between the first daughter's momentum
and the RHN boost direction in the RHN rest frame. For isotropic
decays, either daughter's energy is uniformly distributed between
\begin{equation}
E_-=\frac{E-p}{2},\qquad E_+=\frac{E+p}{2}.
\end{equation}
We define $F$ as the fraction of the total daughter energy above
$E_c$. Since each decay produces two daughters with total energy $E$,
\begin{equation}
F(E,p,T)=\frac{2}{pE}
\int_{E_-}^{E_+}dE_d\,E_d\,\Theta(E_d-E_c).
\label{eq:rhn_cascade_fraction}
\end{equation}
Here the factor $1/p$ follows from the uniform angular distribution:
$dE_d=(p/2)\,d\cos\theta^*$. The result is
\begin{equation}
F=
\begin{cases}
1, & E_c\leq E_-,\\[2pt]
\dfrac{E_+^2-E_c^2}{pE}, & E_-<E_c<E_+,\\[6pt]
0, & E_c\geq E_+.
\end{cases}
\end{equation}

The plasma-frame decay rate is $\Gamma_iM_N/E$, so the total energy
injection rate into SM particles is
$Q_{\rm SM}=\sum_i\Gamma_iM_Nn_i$. Weighting the injected energy by
the fraction above threshold gives
\begin{equation}
Q_{\rm hard}=
\sum_i\frac{g_N\Gamma_iM_N}{2\pi^2}
\int_0^\infty dp\,p^2 f_i(p,t)F(E,p,T)\mathcal G,
\label{eq:rhn_cascade_source}
\end{equation}
where $g_N=2$ for each Majorana RHN. We also impose
\begin{equation}
\mathcal G=\Theta\!\left(
\frac{\Gamma_{\rm split}(E_+)}{H}-10\right).
\end{equation}
Since the splitting rate decreases with energy, evaluating it at
$E_+$ provides a conservative criterion for rapid splittings
throughout the daughter-energy interval. This condition checks that
the cascade develops efficiently in the assumed bath.

With this $Q_{\rm hard}$, Eq.~\eqref{eq:rhn_cascade_scaling} supplies
the cascade source in the higgsino number-density equation,
\begin{equation}
\dot n_\chi+3Hn_\chi=
\langle\sigma_{\rm ann}v\rangle
(n_{\chi,\rm eq}^2-n_\chi^2)+S_{\rm cas}.
\label{eq:rhn_cascade_boltzmann}
\end{equation}
RHN decays into a higgsino and a slepton would provide an additional
source if $M_N>m_\chi+m_{\widetilde L}$. This channel is closed in
the light-RHN parameter region of interest and is neglected in the
following analysis. At larger $M_N$ where it is open, the displayed calculation omits this additional contribution.

As for the production from the thermal bath, 
in the limit of negligible subsequent annihilation, 
the contribution from the thermalization cascade 
to the final higgsino abundance is
\begin{equation}
Y_\chi^{\rm cas}\simeq\frac{1}{S_f}
\int dt\,a^3(t)S_{\rm cas}(t).
\label{eq:higgsino_cascade_yield}
\end{equation}
In this limit, the total higgsino yield is given by 
$Y_\chi=Y_\chi^{\rm bath}+Y_\chi^{\rm cas}$.

\subsection{Higgsino Relic Abundance}
\label{sec:higgsino_relic_abundance}

We obtain the higgsino relic abundance by solving
Eq.~\eqref{eq:rhn_cascade_boltzmann} together with the
Boltzmann equations of Sec.~\ref{sec:rhn_reheating}.
To quantify the importance of the thermalization cascade,
we compute the relic abundance both including and neglecting
this contribution.

\begin{figure}[t]
\centering
\includegraphics[width=\columnwidth]{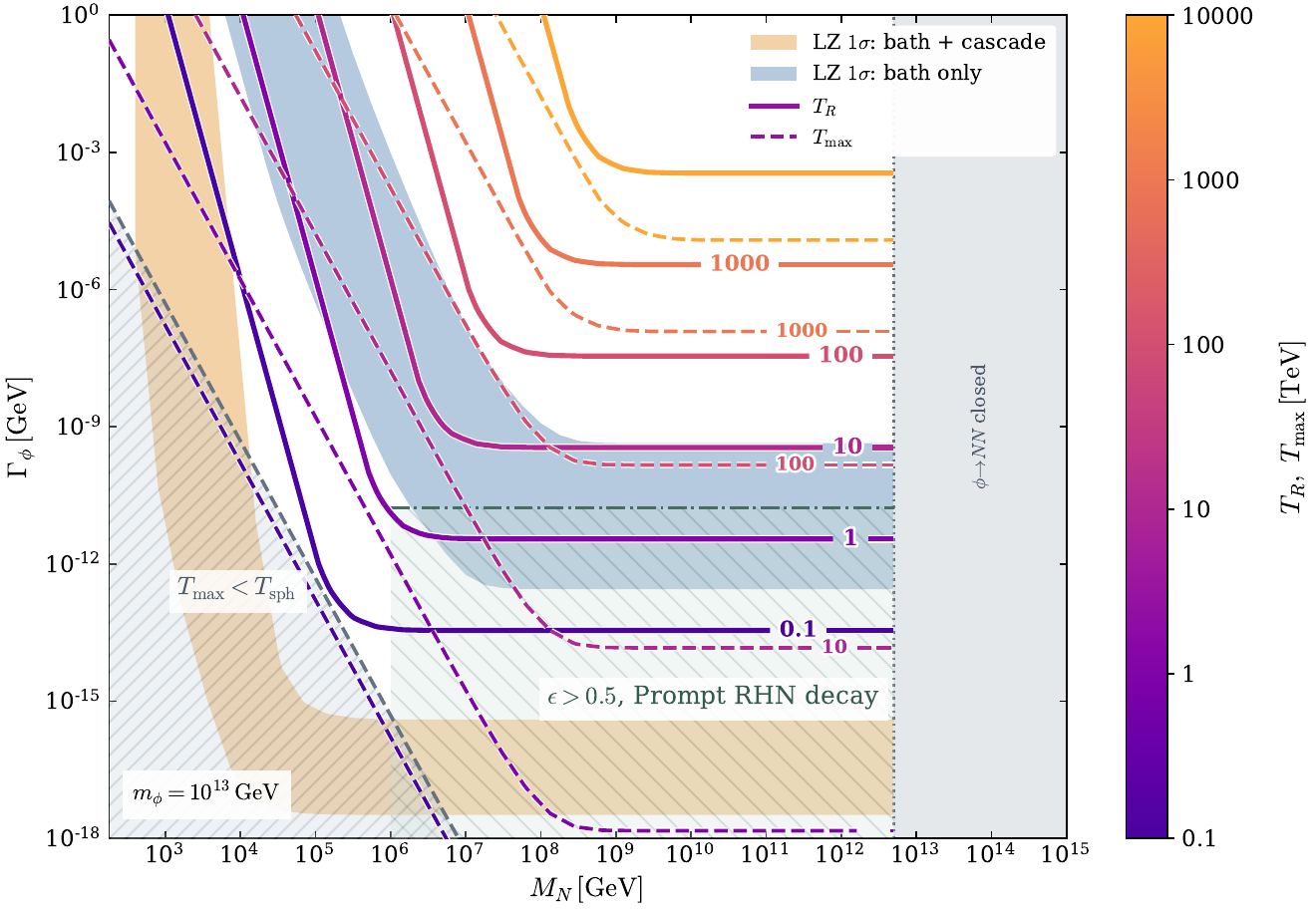}
\caption{Higgsino relic abundance in the $(M_N,\Gamma_\phi)$ plane for
$m_\phi=10^{13}\,\mathrm{GeV}$. The blue and orange bands yield
$\Omega_\chi h^2\simeq0.12$ within the LZ-motivated $1\sigma$ higgsino
mass range, respectively without and with the cascade source. Solid
(dashed) contours show $T_R$ ($T_{\max}$) in TeV. The hatched regions
indicate $T_{\max}<T_{\rm sph}=131.7\,\mathrm{GeV}$ and, at large
$M_N$, a required CP asymmetry above $0.5$ even for complete sphaleron
conversion and vanishing washout. The gray region is kinematically
inaccessible to $\phi\to NN$.}
\label{fig:higgsino_relic}
\end{figure}

The two histories in Fig.~\ref{fig:thermal_histories}
illustrate how the timing of RHN decay affects higgsino production.
In the prompt case, production follows energy transfer from the
inflaton, whereas delayed RHN decays continue to inject energetic
particles after the inflaton has decayed. The yield evolves as the
source, annihilation, and entropy production compete, and approaches
its final value after reheating.

Figure~\ref{fig:higgsino_relic} shows the parameter region yielding the
observed abundance for higgsino masses in the LZ-motivated interval. Here $T_{\max}$ and $T_R$ refer to the RHN decay history
defined in Sec.~\ref{sec:rhn_reheating}. The orange band includes the cascade contribution, while the
blue band retains thermal production alone. The additional nonthermal
source allows the observed abundance at lower reheating temperatures.
For heavy RHNs decaying promptly, obtaining a low $T_R$ requires a
small inflaton decay width. As discussed below, this branch is
strongly constrained by leptogenesis. For lighter RHNs, delayed decays
allow low-temperature reheating even with a much larger
$\Gamma_\phi$. 
Of particular interest is the light-RHN regime with
$M_N\sim\mathcal{O}(1)\,\mathrm{TeV}$, which, as we shall
see below, is the only viable region for simultaneously
explaining the observed DM abundance and baryon
asymmetry in our framework.
In this region, the required inflaton decay width,
$\Gamma_\phi\sim10^{-6}$--$1\,\mathrm{GeV}$, naturally
corresponds to a dimensionless coupling
$|Y|\sim10^{-3}$--$1$, owing to the Planck suppression
of the inflaton--RHN interaction inherent in this
supersymmetric inflation model.

In the hatched region with $T_{\max}<T_{\rm sph}$,
the bath remains too cold for sphaleron conversion during RHN decay. Combining the DM and baryogenesis requirements favors a
light-RHN region with masses of order TeV, $T_{\max}$ of order TeV,
and $T_R$ of order $0.1\,\mathrm{TeV}$; for the delayed benchmark,
$M_N=7\,\mathrm{TeV}$, $T_{\max}\simeq1.4\,\mathrm{TeV}$, and
$T_R\simeq106\,\mathrm{GeV}$.
If we further require $T_R>T_{\rm sph}$, only a small corner of the parameter space in Fig.~\ref{fig:higgsino_relic} remains viable, roughly corresponding to $\Gamma_\phi\gtrsim 10^{-3}\,\mathrm{GeV}$.

An order-of-magnitude estimate illustrates the low reheating
temperature in the prompt-decay regime. If the cascade threshold
remains open until reheating and higgsino annihilation is negligible,
$Q_{\rm hard}/H$ around $T_R$ is of order $\rho_R$. Using
$\rho_R/s\simeq3T_R/4$, we find
\begin{equation}
Y_\chi^{\rm cas}\sim
\left.\frac{S_{\rm cas}}{Hs}\right|_{T_R}
\sim\frac{\rho_R}{s}\frac{T_R^2}{m_\chi^3}
\sim\frac34\left(\frac{T_R}{m_\chi}\right)^3.
\label{eq:yield_scaling}
\end{equation}
The observed abundance requires
$m_\chi Y_\chi^{\rm obs}\simeq4.4\times10^{-10}\,\mathrm{GeV}$,
which gives
\begin{equation}
T_R\sim15\,\mathrm{GeV}
\left(\frac{m_\chi}{2.49\,\mathrm{PeV}}\right)^{2/3}.
\label{eq:prompt_numeric}
\end{equation}
This is consistent at the order-of-magnitude level with the prompt
benchmark, $T_R\simeq11\,\mathrm{GeV}$. The estimate assumes prompt
energy transfer and production near the end of reheating. When RHN
decays are delayed, or their daughters fall below
Eq.~\eqref{eq:rhn_cascade_threshold} before reheating completes, the
full time evolution is needed.

\section{Leptogenesis at Low Reheating Temperatures}
\label{sec:leptongenesis}

The RHN decays responsible for reheating and nonthermal higgsino
production can also generate the baryon asymmetry~\cite{Abdallah:2012nm,Senoguz:2007hu,Ghoshal:2025iil,Zhang:2023oyo,Garcia:2026ulw}. We now determine
the parameter region in which these processes yield a consistent
cosmological history and reproduce the observed baryon abundance,
$Y_{\Delta B}^{\rm obs}\simeq8.7\times10^{-11}$
\cite{Planck:2018vyg}.

The lepton asymmetry produced per decay of $N_i$ is
\begin{equation}
 \epsilon_i^L=
 \frac{\Gamma(N_i\to\ell H)-\Gamma(N_i\to\bar\ell H^\dagger)}
 {\Gamma(N_i\to\ell H)+\Gamma(N_i\to\bar\ell H^\dagger)}.
 \label{eq:lepto_eps_def}
\end{equation}
For hierarchical RHN masses, the seesaw bound makes this asymmetry
small at low scales: for $M_N\sim1\,{\rm TeV}$, it is typically at
most of order $10^{-13}$ \cite{Davidson:2002qv}. We instead consider
the nearly degenerate pair $M_{1,2}=M_N\mp\Delta M/2$. The self-energy
contribution is then enhanced and can be estimated as
\cite{Pilaftsis:1997jf,Pilaftsis:2003gt}
\begin{equation}
 \begin{split}
 \epsilon_i^L\simeq
 \frac{{\rm Im}[(y^{\nu\dagger}y^\nu)_{ij}^2]}
 {(y^{\nu\dagger}y^\nu)_{ii}(y^{\nu\dagger}y^\nu)_{jj}}
 \frac{(M_i^2-M_j^2)M_i\Gamma_j}
 {(M_i^2-M_j^2)^2+M_i^2\Gamma_j^2},
 \end{split}
 \label{eq:lepto_eps_full}
\end{equation}
For an illustrative common width
$\Gamma_N=(\Gamma_1+\Gamma_2)/2$ and $\Delta M\ll M_N$, the
magnitude becomes
\begin{equation}
 |\epsilon_i^L|\simeq|\delta_{\rm CP}|\frac{x}{1+x^2},
 \qquad x\equiv\frac{2\Delta M}{\Gamma_N},
 \label{eq:lepto_eps}
\end{equation}
where $|\delta_{\rm CP}|\leq1$ denotes the magnitude of the Yukawa
factor in Eq.~\eqref{eq:lepto_eps_full}. In this approximation the
asymmetry is largest at $\Delta M=\Gamma_N/2$ and satisfies
$|\epsilon_i^L|\leq1/2$. The simplified expression is useful for
estimating the required mass splitting; near or below the width,
coherent RHN mixing and oscillations require a more complete
quantum-kinetic treatment~\cite{BhupalDev:2014pfm,Jukkala:2021sku}.

Electroweak sphalerons convert part of the lepton asymmetry into a
baryon asymmetry while conserving $B-L$. For each lepton flavour we
define the sphaleron-conserved charge
$\Delta_\alpha\equiv B/3-L_\alpha$, so that
$\sum_\alpha\Delta_\alpha=B-L$. The $\Delta_\alpha$ asymmetry
produced per RHN decay is
$\epsilon^\Delta_{i\alpha}=-\epsilon^L_{i\alpha}$, where
$\sum_\alpha\epsilon^L_{i\alpha}=\epsilon_i^L$. Since entropy is
produced during reheating, it is convenient to evolve the comoving
charge
\begin{equation}
 \mathcal A_\alpha\equiv a^3 n_{\Delta_\alpha}.
 \label{eq:lepto_charge_definition}
\end{equation}
Its evolution is
\begin{equation}
 \dot{\mathcal A}_\alpha
 =\sum_i\epsilon^\Delta_{i\alpha}\dot{\mathcal D}_i
 -\sum_\beta W_{\alpha\beta}\mathcal A_\beta,
 \label{eq:lepto_comoving_evolution}
\end{equation}
where $i=1,2$ labels the RHNs and $\alpha,\beta=e,\mu,\tau$ label
lepton flavours. The first term describes asymmetry production by
RHN decays, while the second accounts for washout.

The RHNs are injected nonthermally and continue to decay as their
momenta redshift. Their decay rate must therefore be evaluated using
the actual distribution $f_i(p,t)$ obtained in
Sec.~\ref{sec:rhn_reheating}, rather than an equilibrium distribution.
The number of decays per unit time and comoving volume is
\begin{equation}
 \dot{\mathcal D}_i(t)=
 a^3\frac{g_N\Gamma_i}{2\pi^2}
 \int_0^\infty dp\,p^2\frac{M_i}{E_i}f_i(p,t),
 \label{eq:lepto_comoving_decay_count}
\end{equation}
with $g_N=2$. The factor $M_i/E_i$ again accounts for time dilation.

The asymmetry can be washed out by inverse decays of thermal leptons
and Higgs bosons. Neglecting spectator effects and other washout
processes, we apply the diagonal approximation
$W_{\alpha\beta}\simeq W_\alpha^{\rm ID}\delta_{\alpha\beta}$.
The inverse-decay washout rate is defined by its effect on the
lepton asymmetry $n_{\Delta\ell_\alpha}\equiv
n_{\ell_\alpha}-n_{\bar\ell_\alpha}$. The collision term is
\begin{equation}
 \begin{split}
 \left.\frac{dn_{\Delta\ell_\alpha}}{dt}\right|_{\rm ID}
 =-\sum_i \Delta \gamma_{\alpha,i}
 \equiv-W_\alpha^{\rm ID}n_{\Delta\ell_\alpha}.
 \end{split}
 \label{eq:lepto_inverse_decay_definition}
\end{equation}
An excess of leptons makes their inverse decays more frequent than
those of antileptons, tending to erase the asymmetry. Here
$\Delta\gamma_{\alpha,i}\equiv\gamma(\ell_\alpha H\to N_i)
-\gamma(\bar\ell_\alpha H^\dagger\to N_i)$.
Although the injected RHNs are far from equilibrium, the leptons
and Higgs bosons entering the inverse decays belong to the thermal bath.
By detailed balance, the equilibrium inverse-decay reaction density
equals the equilibrium decay reaction density,
\begin{equation}
 \gamma_{D,i}^{\rm eq}
 =n_{N_i}^{\rm eq}\Gamma_i\frac{K_1(z_i)}{K_2(z_i)},\quad
 n_{N_i}^{\rm eq} =\frac{g_NM_i^2T}{2\pi^2}K_2(z_i),
 \label{eq:lepto_equilibrium_decay_density}
\end{equation}
where $z_i=M_i/T$ and $K_n$ is a modified Bessel function. The ratio
$K_1/K_2$ is the thermal average of the time-dilation factor
$M_i/E_i$.
For a small lepton chemical potential $\mu_{\ell_\alpha}$, the
difference between the inverse-decay reaction densities and number densities are
\begin{equation}
\sum_i\Delta \gamma_{\alpha,i}\simeq
 \sum_i P_{i\alpha}\gamma_{D,i}^{\rm eq}
 \frac{\mu_{\ell_\alpha}}{T}, \quad 
 n_{\Delta\ell_\alpha} \simeq
 2n_\ell^{\rm eq}\frac{\mu_{\ell_\alpha}}{T}.
 \label{eq:lepto_inverse_decay_chemical}
\end{equation}
Here $n_\ell^{\rm eq}=2T^3/\pi^2$ is the equilibrium
density of one lepton doublet and $P_{i\alpha}=|y^\nu_{\alpha i}|^2/
(y^{\nu\dagger}y^\nu)_{ii}$ is the CP-even branching fraction into
flavour $\alpha$. For our numerical calculation, we use
$(P_{1e},P_{1\mu},P_{1\tau})=(0.30,0.23,0.47)$ and
$(P_{2e},P_{2\mu},P_{2\tau})=(0.022,0.56,0.42)$. Substituting
these relations into Eq.~\eqref{eq:lepto_inverse_decay_definition}, we
obtain
\begin{equation}
 W_\alpha^{\rm ID}
\simeq\sum_i P_{i\alpha}
 \frac{\gamma_{D,i}^{\rm eq}}{2n_\ell^{\rm eq}}
=\sum_i P_{i\alpha}\frac{\Gamma_i}{4}z_i^2K_1(z_i).
 \label{eq:lepto_washout_diagonal}
\end{equation}

We denote the initial time of the numerical evolution
by $t_{\rm i}$ and the sphaleron freeze-out time by
$t_{\rm sph}$, defined by
$T(t_{\rm sph}) \equiv T_{\rm sph} \simeq 131.7\,\mathrm{GeV}$
during the cooling phase.
For vanishing initial asymmetry, Eq.~\eqref{eq:lepto_comoving_evolution}
has the solution
\begin{equation}
 \mathcal A_\alpha(t_{\rm sph})=\sum_i\int_{t_i}^{t_{\rm sph}}dt\,
 \epsilon^\Delta_{i\alpha}\dot{\mathcal D}_i(t)
 \exp\!\left[-\int_t^{t_{\rm sph}}dt'\,W_\alpha^{\rm ID}(t')\right],
 \label{eq:tutorial_integral}
\end{equation}
where the exponential gives the fraction of the asymmetry surviving
washout. We take $t_s$ to be the time sphaleron freezes out with temperature $T_{\rm sph}=131.7\,{\rm GeV}$
\cite{DOnofrio:2014rug}. Asymmetry produced after sphaleron freeze-out
is no longer efficiently converted into baryon number.
For both RHNs we take a common $B-L$ asymmetry per decay, $\epsilon$, with $\epsilon^\Delta_{i\alpha}=P_{i\alpha}\epsilon$.
In the
instantaneous-freeze-out approximation, the final baryon yield is
\begin{equation}
 Y_{\Delta B}=\frac{28}{79}\epsilon\,\mathcal I,
 \label{eq:lepto_YB}
\end{equation}
with
\begin{equation}
 \mathcal I=\frac{1}{S_f}\sum_{i,\alpha}P_{i\alpha}
 \int_{t_i}^{t_{\rm sph}}\!dt\,\dot{\mathcal D}_i(t)
 e^{-\int_t^{t_{\rm sph}}dt'\,W_\alpha^{\rm ID}(t')}.
 \label{eq:lepto_I}
\end{equation}
Here, $S_f \equiv (a^3s)_f$ is the final comoving entropy. We use the SM
conversion factor because the superpartners and the heavy Higgs
bosons are much heavier than $T_{\rm sph}$ \cite{Harvey:1990qw}.
The denominator accounts for entropy released even after sphaleron
freeze-out.
Therefore, $\mathcal I$ is the number of RHN decays before sphaleron
freeze-out per unit final entropy, weighted by the survival factor.

For a given history, the required magnitude of the CP asymmetry is
\begin{equation}
 \epsilon_{\rm req}=\frac{79}{28}
 \frac{Y_{\Delta B}^{\rm obs}}{\mathcal I}.
 \label{eq:lepto_epsilon_req}
\end{equation}
The approximation in
Eq.~\eqref{eq:lepto_eps} limits
$\epsilon_{\rm req}\leq|\delta_{\rm CP}|/2 \leq 1/2$.

This condition explains the large-$M_N$ constraint in
Fig.~\ref{fig:higgsino_relic}. In the prompt regime, each inflaton
decay produces two RHNs. For instantaneous reheating, the total RHN
decay count per final entropy is approximately
\begin{equation}
 Y_N^{\rm dec}\sim
 \frac{2\rho_\phi/m_\phi}{s}
 \sim\frac{3T_R}{2m_\phi}.
 \label{eq:lepto_prompt_yield}
\end{equation}
Even if all decays occur before sphaleron freeze-out and washout is
neglected, the maximal asymmetry in our approximation gives
\begin{equation}
 Y_{\Delta B}\lesssim
 \frac{28}{79}\frac12\frac{3T_R}{2m_\phi}.
 \label{eq:lepto_bound}
\end{equation}
For $m_\phi=10^{13}\,{\rm GeV}$, reproducing the observed abundance
then requires $T_R\gtrsim3\,{\rm TeV}$ at the level of this sudden
reheating estimate. The precise bound depends on the continuous
thermal history and on the fraction of decays occurring before
sphaleron freeze-out. On the prompt-decay relic band, the reheating
temperature is instead much smaller, so this regime cannot produce
enough baryon asymmetry even in the optimistic limit above.

For delayed decays, the RHN energy is reduced by redshift before the
energy is transferred to radiation. 
As estimated in \geqn{eq:rhn_decay_energy},
RHNs carry a characteristic energy $E_N^{\rm dec}$. Their decay
count can be estimated as
\begin{equation}
 Y_N^{\rm dec}\sim\frac{\rho_R}{sE_N^{\rm dec}}
 \sim\frac{3T_R}{4E_N^{\rm dec}}.
 \label{eq:lepto_delayed_yield}
\end{equation}
Since $E_N^{\rm dec}\ll m_\phi/2$, the RHN relic can be enhanced.
For the delayed benchmark in Fig.~\ref{fig:thermal_histories},
$M_N=7\,{\rm TeV}$, $T_{\max}\simeq1.4\,{\rm TeV}$, and
$T_R\simeq106\,{\rm GeV}$. The numerical evolution gives
$\mathcal I\simeq1.6\times10^{-7}$, corresponding to
$\epsilon_{\rm req}\simeq1.5\times10^{-3}$. This is readily below the
maximum of the resonant estimate and can be achieved.
Defining
$\bar m\equiv(m_1^{\rm eff}+m_2^{\rm eff})/2
=29.3\,\mathrm{meV}$,
we have $\Gamma_N\simeq M_N^2\bar m/(8\pi v^2)$.
For $\Delta M\gg\Gamma_N$, the magnitude of the CP
asymmetry reduces to
\begin{equation}
 |\epsilon| \sim 
 |\delta_{\rm CP}|\frac{\Gamma_N}{2\Delta M}
 = |\delta_{\rm CP}| \left( \frac{M_N}{\Delta M} \right) \left( \frac{\bar m M_N}{16 \pi v^2} \right).
 \label{eq:lepto_DeltaM}
\end{equation}
The factor $M_N/\Delta M$ enhances the small seesaw-scale decay
asymmetry. With the widths in Sec.~\ref{sec:rhn_reheating},
\begin{equation}
 |\epsilon|\sim2\times10^{-14}|\delta_{\rm CP}|
 \left(\frac{M_N}{1\,{\rm TeV}}\right)
 \frac{M_N}{\Delta M}.
 \label{eq:lepto_enhancement}
\end{equation}
For the benchmark, $\Gamma_N\simeq1.9\times10^{-9}\,{\rm GeV}$ and
$|\delta_{\rm CP}|=1$ give
$\Delta M/M_N\simeq9\times10^{-11}$, compared with the resonance at
$\Gamma_N/(2M_N)\simeq1.4\times10^{-13}$. The required splitting thus
lies on the large-splitting side of the resonance. We discuss how an approximate symmetry can protect such a small splitting in Appendix~\ref{app:rhn_symmetry}.

\begin{figure}[t]
\centering
\includegraphics[width=\columnwidth]{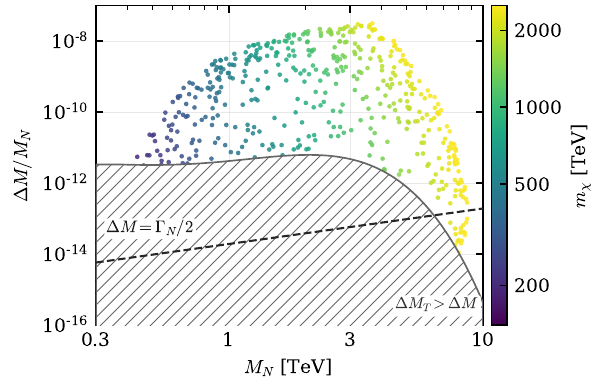}
\caption{RHN mass splitting required to reproduce the observed baryon
asymmetry on the LZ-motivated higgsino relic band, for
$m_\phi=10^{13}\,{\rm GeV}$ and maximal CP factor. The color indicates
$m_\chi$. Points show solutions of the simplified resonant expression,
including washout and entropy dilution; the dashed line marks
$\Delta M=\Gamma_N/2$. In the hatched region the estimated thermal
splitting at $T_{\max}$ exceeds the vacuum splitting.}
\label{fig:deltaM}
\end{figure}

Figure~\ref{fig:deltaM} shows the mass splittings obtained by scanning
the predicted RHN mass band, $0.38\,{\rm TeV}\lesssim M_N\lesssim8.7\,{\rm TeV}$. The figure displays both algebraic
branches of Eq.~\eqref{eq:lepto_eps}; the analytic estimate above
describes the large-splitting branch. In much of the allowed region
the required asymmetry is well below its resonant maximum, and the
large-branch splitting can reach $\Delta M/M_N\sim3\times10^{-8}$.
The value inferred for any particular history depends on the required
asymmetry and CP factor, as illustrated by the benchmark. Neglecting the off-diagonal widths, we estimate the thermal mass splitting as $\Delta M_T\simeq(\pi/4)(T/M_N)^2|\Gamma_2-\Gamma_1|$~\cite{Granelli:2020ysj}.
The hatching marks where the estimated thermal correction
$\Delta M_T$ at $T_{\max}$ exceeds the vacuum splitting. There the
vacuum estimate alone is insufficient; the hatching is not by itself
a proof of exclusion.
For our benchmark, the one-loop vacuum correction to the RHN
mass splitting induced by neutrino Yukawa interactions is
$|\delta M_{\rm vac}|/M_N
\simeq M_N|m_2^{\rm eff}-m_1^{\rm eff}|/
8\pi^2 v^2
\simeq 10^{-13}$,
which is negligible compared with the required mass splitting
on the large-splitting branch.
Likewise, points near or below
$\Delta M\sim\Gamma_N$ require a treatment of coherent RHN mixing and
oscillations. These effects, together with a consistent flavoured
Yukawa calculation, can modify the region inferred from the simplified
decay-asymmetry formula.

\section{Conclusions and Discussion}

The reheating temperature $T_R$ is a key parameter in the 
history of the Universe, yet little is known about its value.
Big Bang nucleosynthesis sets a lower bound on $T_R$ at the MeV
scale~\cite{Kawasaki:2000en,deSalas:2015glj,Akita:2026sqe}.
Successful leptogenesis, however, can be challenging if $T_R$
lies far below the electroweak sphaleron freeze-out temperature,
$T_{\rm sph}\simeq 130\,\mathrm{GeV}$~\cite{DOnofrio:2014rug}.
The cosmological implications of low-temperature reheating have
therefore been widely studied~\cite{Giudice:2000ex,Feldstein:2013uha,Garcia:2026ulw,Ibe:2026hyg,Henrich:2025gsd}.
Interestingly, the heavy higgsino interpretation of recent direct
detection data~\cite{Langhoff:2026ujr} provides a new motivation
for nonthermal heavy DM production at low reheating
temperatures~\cite{Pallis:2026jdc}.

On the other hand, high-scale inflation could be confirmed by forthcoming observations
of cosmic microwave background $B$ modes~\cite{Steiger:2026BICEPArray,LiteBIRD:2026Overview}
if a large primordial tensor-to-scalar ratio of $r\simeq 0.001$ is observed.
In this work, we have investigated whether the low-temperature
reheating required by this DM interpretation can be realized within
a high-scale inflationary framework while simultaneously accounting
for the observed baryon asymmetry through nonthermal
leptogenesis. 
To this end, we have considered a supersymmetric
scenario in which an inflaton with $m_\phi=10^{13}\,\mathrm{GeV}$
decays predominantly into RHNs, whose subsequent decays reheat the
SM bath and generate the lepton asymmetry. Higgsinos are produced
both through scatterings within the thermal bath and through the
thermalization cascade of the energetic RHN decay products.

Our central prediction is that the RHNs responsible for reheating
and leptogenesis have masses at the TeV scale. For the $1\sigma$
higgsino mass range considered in this work, the observed DM
abundance and baryon asymmetry together select the mass interval
\[
    0.38\,\mathrm{TeV} \lesssim M_N \lesssim 8.7\,\mathrm{TeV}.
\]
The DM abundance alone allows both prompt and delayed RHN decays.
If the RHNs decay promptly, the cascade overproduces higgsinos
unless $T_R$ is of order $10\,\mathrm{GeV}$ or lower. Such low
temperatures preclude successful leptogenesis in our setup.

In the delayed regime, relativistic time dilation allows the RHN
momenta to redshift substantially before decay. At fixed $T_R$,
this suppresses higgsino production in the cascade and increases
the number of RHN decays per unit of final entropy. The two
abundances can then be reproduced for $T_R$ of order
$100\,\mathrm{GeV}$. Crucially, $T_R$ in this regime is set
primarily by $M_N$ and depends only weakly on the inflaton decay
width. The cosmological requirement on $T_R$ thus translates into
a prediction for the RHN mass.

Successful leptogenesis can be achieved even
for $T_R<T_{\rm sph}$. This is possible because, during
reheating, the temperature of the SM bath can be substantially
higher than $T_R$, while the energy density of the Universe
is still dominated by highly relativistic nonthermal RHNs.
A fraction of these RHNs decay while sphaleron processes
are still active, allowing the generated lepton asymmetry
to be partially converted into a baryon asymmetry before
the completion of reheating.
The CP asymmetry required for successful leptogenesis can be
obtained from two nearly degenerate RHNs with a relative mass
splitting of $\Delta M/M_N\sim10^{-12}$--$10^{-8}$.
As discussed in Appendix~\ref{app:rhn_symmetry}, the small splitting
and the light neutrino masses can both naturally arise from the breaking of
an approximate $Z_4$ symmetry.

From a phenomenological perspective, the predicted RHN mass
range is particularly interesting for searches at the FCC-hh
and future muon colliders~\cite{Das:2016hof,Li:2023tbx,Mekala:2023diu}.
Given the small active--sterile mixing in our scenario, observable
production rates would likely require additional
interactions~\cite{Liu:2022kid,Keung:1983uu,Nemevsek:2023hwx}.

Beyond the supersymmetric framework considered here, the
same mechanism can also be realized in models with a stable
vectorlike electroweak fermion doublet in place of the higgsino,
as in $E_6$-inspired models~\cite{Nakayama:2010vs}.

Our results thus provide a new scenario for heavy higgsino DM
production and low-scale nonthermal leptogenesis. Within this
high-scale inflationary framework, confirmation of the heavy
higgsino interpretation of direct detection data would point to
a TeV-scale seesaw.

\section{acknowledgments}
We thank Mathieu Gross for useful discussions.
J. S. is supported by the Japan Society for the Promotion of Science (JSPS) as a part of the JSPS Postdoctoral Program (Standard) with grant number: P25018. S.U. acknowledge support from the IN2P3 (CNRS) Master Project, ``Hunting for Heavy Neutral Leptons'' (12-PH-0100). 
T. T. Y. is supported by the MEXT KAKENHI Grants No. 24H02244.
Both J. S. and T. T. Y. are supported by the World Premier International Research Center Initiative (WPI), MEXT, Japan (Kavli IPMU).

\appendix
\section{Symmetry protection of the RHN mass splitting}
\label{app:rhn_symmetry}

The small mass splitting between RHNs can be protected by an approximate global $Z_4$
symmetry. Related symmetry-protected seesaw scenarios have been
considered in Ref.~\cite{Penedo:2017knr}. Here, $Z_4$ is distinct
from ordinary lepton number and acts on the RHN sector. We assign
\begin{equation}
 Q'(N_{1R})=-1,\qquad Q'(N_{2R})=+1,
 \label{eq:app_charges}
\end{equation}
while keeping $Q'(L_\ell)=Q'(H_u)=0$.

In the symmetric limit, the allowed RHN mass term is
\begin{equation}
 \mathcal L_M^{(0)}
 =-M N_{1R}^{T}C^{-1}N_{2R}
 +\text{h.c.},
 \label{eq:app_symmetric_lagrangian}
\end{equation}
where $C$ is the charge-conjugation matrix. The corresponding
RHN mass matrix is
\begin{equation}
 M_N^{(0)}=
 M\begin{pmatrix}
 0&1\\
 1&0
 \end{pmatrix}.
 \label{eq:app_symmetric_mass}
\end{equation}
The two physical Majorana states are degenerate and form a
Dirac fermion. Their Yukawa couplings to the SM lepton doublets
vanish in this limit.

We introduce two small dimensionless parameters,
$\eta$ and $\bar\eta$, which explicitly break $Z_4$.
For power counting, they may be treated as spurions with charges
\begin{equation}
 Q'(\eta)=+1,\qquad Q'(\bar\eta)=-1,
 \qquad
 |\eta|\sim|\bar\eta|\ll1.
 \label{eq:app_spurions}
\end{equation}
Here $\eta$ and $\bar\eta$ are independent parameters;
the bar does not denote complex conjugation. They could
alternatively arise from the vacuum expectation values of fields
with charges $+1$ and $-1$, respectively.

The leading symmetry-breaking Majorana mass terms can be written
as
\begin{align}
 \mathcal L_M^{\rm br}
 =-\frac{M}{2}\bigl(
 &c_1\eta^2
 N_{1R}^{T}C^{-1}N_{1R}
 \nonumber\\
 &+c_2\bar\eta^2
 N_{2R}^{T}C^{-1}N_{2R}
 \bigr)+\text{h.c.},
 \label{eq:app_breaking_lagrangian}
\end{align}
while the Yukawa interactions take the form
\begin{align}
 \mathcal L_Y=-\sum_\ell\bigl(
 &y_{\ell1}\bar\eta\,
 \overline{N_{1R}} (H_u^c)^\dagger L_\ell
 \nonumber\\
 &+y_{\ell2}\eta\,
 \overline{N_{2R}} (H_u^c)^\dagger L_\ell
 \bigr)+\text{h.c.}
 \label{eq:app_yukawa_lagrangian}
\end{align}
We define $H_u^c\equiv i\sigma_2 H_u^*$. The coefficients $c_i$ and $y_{\ell i}$ are dimensionless.
The RHN mass matrix is then
\begin{equation}
 M_N=M
 \begin{pmatrix}
 c_1\eta^2&1\\
 1&c_2\bar\eta^2
 \end{pmatrix},
 \label{eq:app_broken_mass}
\end{equation}
and the effective Yukawa couplings are
\begin{equation}
 g_{\ell1}=y_{\ell1}\bar\eta,
 \qquad
 g_{\ell2}=y_{\ell2}\eta.
 \label{eq:app_yukawa}
\end{equation}

For real parameters, the relative RHN mass splitting is, to
leading order,
\begin{equation}
 \frac{\Delta M}{M}
 \simeq
 \left|c_1\eta^2+c_2\bar\eta^2\right|.
 \label{eq:app_splitting}
\end{equation}
For order-one $c_i$ and $|\eta|\sim|\bar\eta|$, the
natural size is therefore
\begin{equation}
 \frac{\Delta M}{M}\sim\eta^2,
 \label{eq:app_splitting_estimate}
\end{equation}
up to possible cancellations.

Both Yukawa couplings are of order $\eta$, so the seesaw
contribution to the light-neutrino masses has the characteristic
size
\begin{equation}
 m_\nu\sim\eta^2\frac{v_u^2}{M},
 \qquad
 v_u\equiv\langle H_u^0\rangle,
 \label{eq:app_light_mass}
\end{equation}
assuming order-one $y_{\ell i}$ and no large cancellations.
For $M=1~\mathrm{TeV}$ and $v_u\simeq174~\mathrm{GeV}$,
the range $m_\nu\sim0.01$--$0.05~\mathrm{eV}$ gives
\begin{equation}
 \eta^2\sim
 \frac{m_\nu M}{v_u^2}
 \sim 3\times10^{-13}\text{--}2\times10^{-12}.
 \label{eq:app_eta_estimate}
\end{equation}
The resulting splitting can therefore be of order
$\Delta M/M\sim10^{-12}$, consistent with the range required
for leptogenesis in our scenario.

The small splitting is technically natural in the sense of
't~Hooft~\cite{tHooft:1979rat}: in the limit $\eta,\bar\eta\to0$, the global
$Z_4$ symmetry is restored and the two RHNs become degenerate.
Radiative corrections that break $Z_4$ must involve the
symmetry-breaking parameters, protecting the small splitting.

One may also wonder why the overall RHN mass scale $M$
is much smaller than $\langle\Pi\rangle$, given that the
off-diagonal mass term $N_1N_2$ is allowed by $Z_4$.
This hierarchy can be naturally explained by introducing
an additional $Z_4'$ symmetry under which $\Pi$ carries
charge $+2$, while the RHNs and the inflaton are neutral.
Introducing a small symmetry-breaking parameter $\eta'$
with charge $+1$, the coupling $\Pi N_1N_2$ is suppressed
by $(\eta')^2$, yielding
\begin{equation}
    M \sim (\eta')^2 \langle\Pi\rangle.
\end{equation}
For $\langle\Pi\rangle \sim 10^{13}\,\mathrm{GeV}$,
TeV-scale RHN masses are obtained for
$\eta' \sim 10^{-5}$.
Meanwhile, the inflaton coupling $\phi N_1N_2$ remains
unsuppressed by this symmetry.

\bibliographystyle{apsrev4-1}
\bibliography{references}

\vspace{15mm}
\end{document}